\documentclass[letterpaper, 10 pt, conference]{ieeeconf}
\IEEEoverridecommandlockouts
\usepackage{amsmath,amssymb,amsfonts}

\usepackage{amsthm}
\usepackage{mathtools}
\usepackage{booktabs}
\usepackage{cite}
\usepackage{graphicx}
\usepackage{tikz}
\usepackage{xcolor}
\usetikzlibrary{arrows.meta,positioning}
\usepackage[colorlinks=true,linkcolor=blue,citecolor=blue,urlcolor=blue]{hyperref}
\newtheorem{theorem}{Theorem}
\newtheorem{proposition}[theorem]{Proposition}
\newtheorem{assumption}{Assumption}
\newtheorem{remark}{Remark}
\newtheorem{problem}{Problem}
\newcommand{\R}{\mathbb{R}}
\newcommand{\E}{\mathbb{E}}
\newcommand{\tr}{\mathrm{tr}}
\newcommand{\rank}{\mathrm{rank}}
\newcommand{\Normal}{\mathcal{N}}
\DeclareMathOperator*{\argmin}{arg\,min}
\begin{document}
\title{Path Integral Control for Partially Observed Systems\\ with Controlled Sensing}
\author{Goutam Das, Takashi Tanaka
\thanks{This work is supported by DARPA COMPASS program grant HR0011-25-3-0210 and AFOSR DSCT program grant FA9550-25-1-0347.}
\thanks{The authors are with the Networked Control Systems Lab, Purdue University, West Lafayette, IN 47907, USA. Emails: \{das347,~tanaka16\}@purdue.edu.}}
\maketitle
\begin{abstract}
In this paper, we study path integral control (PIC) for partially observed linear systems with online-configurable sensors. PIC in belief space requires the measurement-driven diffusion of the conditional mean to align with the control authority, a condition referred to as the matching condition.
With a fixed sensor, matching is restrictive because it is a joint property of the plant and sensor and cannot be enforced by the controller when it does not hold.
To address this limitation, we treat the observation matrix as a control variable and characterize the sensing configurations that enforce matching. We show that matching requires at least as many measurement channels as the rank of the control input matrix.
For a fully configurable observation matrix, this channel requirement is also sufficient and yields a closed-form matching matrix. For any sensor satisfying this condition, the covariance follows the same linear differential equation, independent of the particular sensing configuration.
This common covariance trajectory gives explicit limits on the PIC temperature and planning horizon and reduces sensing design to a pointwise minimum-cost problem. Under matching, the actuation Hamilton--Jacobi--Bellman equation is exactly linearizable, so the optimal control retains its path-integral representation.
Numerical studies verify the resulting control law and show that configurable sensing can achieve comparable task performance with lower sensing cost than fixed-pattern sensing at the same innovation rate.
\end{abstract}
%%%%%%%%%%%%%%%%%%%%%%%%%%%%%%%%%%%%%%%%%%%%%%%%%%%%%%%%%%%%%%%%%%%%%%%%%%%%%%%
\section{Introduction}
\label{sec:intro}
\noindent Path integral control (PIC) \cite{kappen2005path} is a sampling-based method for stochastic optimal control. It is widely used in robotic motion planning and autonomous systems \cite{theodorou2010generalized} because, under a matching condition, it replaces a nonlinear Hamilton--Jacobi--Bellman (HJB) equation by a linear equation that can be evaluated through forward sampling \cite{todorov2009efficient}. This idea also underlies model predictive path integral control (MPPI) \cite{williams2018information} and the related methods surveyed in \cite{kazim2024recent}.
Most PIC methods assume that the state is observed directly. In many applications, however, the controller has only noisy measurements and can also configure how those measurements are collected. Examples include active perception, sensor selection \cite{joshi2009sensor}, joint sensing and control design \cite{tzoumas2021lqg}, controlled sensing \cite{krishnamurthy2016partially}, and networked control with limited sensing rates \cite{tanaka2018lqg}. Programmable micromirror arrays \cite{duarte2008single} and reprogrammable metasurfaces \cite{li2019machine} are physical examples of sensors whose observation map can be changed online.
Under partial observation, the controller acts on a conditional distribution, or \emph{belief}, instead of the state itself. A Gaussian belief is described by its conditional mean and covariance, which evolve according to the Kalman--Bucy filter, a description widely used in belief-space planning \cite{van2012motion,nishimura2021sacbp}. Previous work on belief-space PIC \cite{das2026cdc} showed that the relevant noise is then the motion of the conditional mean caused by the measurement innovation. For a fixed sensor, exact path-integral linearization is possible only when this measurement-driven covariance aligns with the control authority. Thus, matching is a fixed property of the plant and sensor and cannot be enforced by the controller.
We instead make the observation matrix a control variable. The sensor is not chosen merely to collect as much information as possible. It is chosen to distribute the innovation in the directions and at the rate required by PIC. This viewpoint is related to sensor design and covariance steering \cite{chen2016optimal,maity2025optimal}, but its objective is different. The central result is that this design is tractable. Every sensing policy that enforces matching produces the same covariance trajectory and the same law for the conditional mean. The sensing configuration can therefore be selected by minimizing its cost independently at each time, after which the actuation policy is computed by the standard path-integral construction.
\begin{figure}[t]
\centering
\begin{tikzpicture}[>={Stealth[length=1.6mm]},thick,font=\footnotesize,
  block/.style={draw,rectangle,minimum height=5.5mm,minimum width=12mm,align=center,inner sep=1.5pt}]
\node[block] (plant)  at (0,1.15)   {Plant};
\node[block] (sensor) at (2.4,1.15) {$C(u^s_t)$};
\node[block] (filter) at (4.8,1.15) {KBF};
\node[block, minimum width=62mm] (ctrl) at (2.4,0) {Controller};
\draw[->] (plant)  -- node[above] {$x_t$} (sensor);
\draw[->] (sensor) -- node[above] {$y_t$} (filter);
\draw[->] (ctrl.north -| plant.south)  -- node[right] {$u^a_t$} (plant.south);
\draw[->] (ctrl.north) -- node[right] {$u^s_t$} (sensor.south);
\draw[->] (filter.south) -- node[right] {$(\mu_t,\Sigma_t)$} (ctrl.north -| filter.south);
\end{tikzpicture}
\caption{Closed loop with controlled sensing. The controller chooses both the actuation $u^a_t$ and the sensing configuration $u^s_t$. KBF denotes the Kalman--Bucy filter.}
\label{fig:blockdiag}
\end{figure}
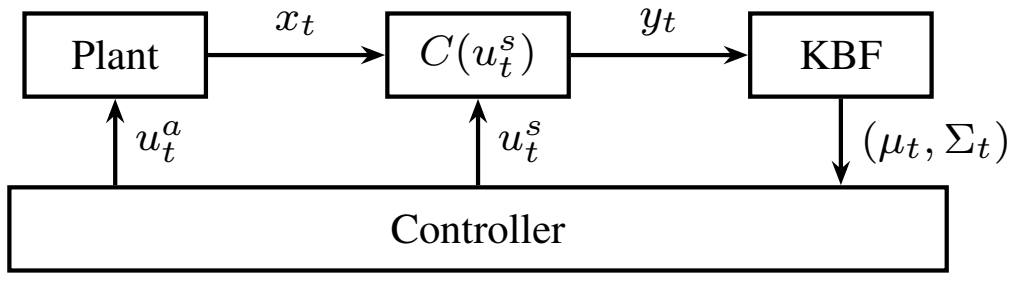
Our contributions are threefold. \emph{(i)} We formulate PIC matching as a sensor-design constraint and determine when two configurable sensing architectures can satisfy it. A fully configurable observation matrix admits a closed-form solution, while fixed measurement directions with configurable gains lead to a conic feasibility test. \emph{(ii)} We show that all matching sensing policies generate the same linear covariance dynamics. This result gives explicit temperature and horizon bounds imposed by covariance positivity. \emph{(iii)} We prove that sensing and actuation separate within the matching class. The minimum-cost sensor is chosen pointwise, and the actuation HJB equation is exactly linearized by the Cole--Hopf transformation.
%%%%%%%%%%%%%%%%%%%%%%%%%%%%%%%%%%%%%%%%%%%%%%%%%%%%%%%%%%%%%%%%%%%%%%%%%%%%%%%
\section{Problem Formulation}
\label{sec:setup}
\noindent We formulate the joint sensing and actuation problem and state the matching condition required for exact path-integral linearization. Consider the partially observed linear system
\begin{align}
dx_t &= A_t x_t\,dt + B u^a_t\,dt + \sigma_w\,dw_t, \label{eq:state}\\
dy_t &= C(u^s_t)\,x_t\,dt + \sigma_o\,d\nu_t, \label{eq:obs}
\end{align}
where $x_t\in\R^n$ is the state, $u^a_t\in\R^m$ is the actuation, and $u^s_t$ configures the sensor. The observation matrix $C(u^s_t)\in\R^{p\times n}$ has $p$ measurement channels. The processes $w_t$ and $\nu_t$ are independent standard Brownian motions. We write $Q:=\sigma_w\sigma_w^\top$ for the process-noise covariance and $R_o:=\sigma_o\sigma_o^\top\succ0$ for the measurement-noise covariance. The controller selects both $u^a_t$ and $u^s_t$ using the observation history, as shown in Fig.~\ref{fig:blockdiag}.
Starting from a Gaussian prior, the conditional distribution of $x_t$ given the observation history remains Gaussian. We denote its mean and covariance by $\mu_t$ and $\Sigma_t\succ0$. Their evolution is governed by the Kalman--Bucy equations \cite{liptser2001statistics}
\begin{align}
\dot\Sigma_t&=A_t\Sigma_t+\Sigma_tA_t^\top+Q-D(\Sigma_t,u^s_t),\label{eq:riccati}\\
d\mu_t&=\bigl(A_t\mu_t+Bu^a_t\bigr)dt+\Sigma_tC(u^s_t)^\top R_o^{-1/2}\,d\beta_t,\label{eq:mu}
\end{align}
where
\begin{equation}
D(\Sigma,u):=\Sigma\,C(u)^\top R_o^{-1}C(u)\,\Sigma
\label{eq:D}
\end{equation}
is the covariance rate of the measurement-driven term in \eqref{eq:mu}. Here $\beta_t$ is a standard Brownian motion with increment $d\beta_t=R_o^{-1/2}(dy_t-C(u^s_t)\mu_t\,dt)$, known as the normalized measurement innovation. The same matrix $D(\Sigma,u)$ appears in \eqref{eq:riccati} as the rate at which sensing reduces the belief covariance. Thus, the sensing configuration determines both how measurements move the conditional mean and how they reduce its uncertainty.
The objective is
\begin{equation}
J=\E\!\left[\phi(\mu_T,\Sigma_T)+\int_0^T\ell(\mu_t,\Sigma_t,u^a_t,u^s_t)\,dt\right],
\label{eq:cost}
\end{equation}
where the stage cost is
\begin{equation}
\ell(\mu,\Sigma,u^a,u^s):=q(\mu,\Sigma)+\tfrac12(u^a)^\top R_a u^a+\rho(u^s).
\label{eq:stage-cost}
\end{equation}
Here $R_a\succ0$ is the actuation weight, and $\rho$ is a nonnegative measurable sensing cost. Admissible policies are required to make \eqref{eq:cost} finite. The state and terminal costs are obtained by averaging the corresponding state-space costs over the Gaussian belief,
\begin{equation}
q(\mu,\Sigma):=\E_{x\sim\Normal(\mu,\Sigma)}[\bar q(x)],\ \
\phi(\mu,\Sigma):=\E_{x\sim\Normal(\mu,\Sigma)}[\bar\phi(x)].
\label{eq:cost-aug}
\end{equation}
Previous work \cite{das2026cdc} showed that exact path-integral linearization in Gaussian belief space requires the measurement-driven covariance of the conditional mean to be proportional to the control authority. For a given temperature $\lambda>0$, this matching condition is
\begin{equation}
D(\Sigma,u)
=\lambda BR_a^{-1}B^\top
=:D^\star.
\label{eq:match}
\end{equation}
Thus, sensing must move the conditional mean in the same directions in which actuation can move it, with their relative scaling determined by $\lambda$. We call a sensing configuration $u$ \emph{matching at $\Sigma$} when it satisfies \eqref{eq:match}. A sensing policy is matching on $[0,T]$ if this equality holds along the covariance trajectory for every $t\in[0,T]$.
\begin{problem}
\label{prob:main}
Determine when a matching sensing policy exists on $[0,T]$ and, within that class, find the sensing and actuation policies that minimize \eqref{eq:cost}.
\end{problem}
Problem~\ref{prob:main} therefore considers sensing and actuation design within the class of sensing policies that satisfy \eqref{eq:match}, rather than unrestricted sensing and control co-design. This restriction preserves the exact path-integral structure while allowing the sensor to enforce the condition required for linearization. Section~\ref{sec:matching} characterizes when such sensing policies exist, and Sections~\ref{sec:conseq}--\ref{sec:pic} develop the resulting sensing and actuation policies.
%%%%%%%%%%%%%%%%%%%%%%%%%%%%%%%%%%%%%%%%%%%%%%%%%%%%%%%%%%%%%%%%%%%%%%%%%%%%%%%
\section{Feasibility of Matching}
\label{sec:matching}
\noindent The matching equation reduces sensor design to determining whether the available sensing architecture can realize the required information matrix. We first derive a condition that applies to any sensor and then study two configurable sensing architectures.
Let $r:=\rank(B)$ be the number of independent actuation directions. Choose any full-column-rank factor $F\in\R^{n\times r}$ satisfying $FF^\top=BR_a^{-1}B^\top$. If $B$ has full column rank, one may simply take $F=BR_a^{-1/2}$.
\begin{proposition}
\label{prop:char}
A sensing configuration matches at $\Sigma$ if and only if
\begin{equation}
C(u)^\top R_o^{-1}C(u)
=\Sigma^{-1}D^\star\Sigma^{-1}
=\lambda\Sigma^{-1}FF^\top\Sigma^{-1}.
\label{eq:char}
\end{equation}
\end{proposition}
\begin{proof}
Multiply \eqref{eq:match} on the left and right by $\Sigma^{-1}$ and use the definition of $D(\Sigma,u)$.
\end{proof}
The left side is the sensor information matrix, which conventional sensor design often seeks to maximize \cite{joshi2009sensor,tzoumas2021lqg}. Here it must equal a particular matrix determined by the actuation directions and the current belief covariance.
\subsection{Minimum number of measurement channels}
\begin{proposition}
\label{prop:rank}
If matching is possible at some positive definite covariance, then $p\ge\rank(B)$. Thus, the sensor must provide at least as many independent measurement channels as the plant has independent actuation directions.
\end{proposition}
\begin{proof}
$\rank\bigl(C^\top R_o^{-1}C\bigr)=\rank(C)\le p$ because $R_o\succ0$, while the right side of \eqref{eq:char} has rank $\rank(B)$ because $\Sigma^{-1}$ and $R_a^{-1}$ are nonsingular.
\end{proof}
This condition also explains why changing only a scalar sensor gain is usually insufficient. For $C(u)=uC_0$, the attainable covariance $D(\Sigma,u)$ can move only along one matrix-valued ray, which will rarely pass through $D^\star$ \cite{das2026cdc}.
\subsection{Fully configurable observation matrix}
\label{sec:combiner}
We first consider a sensing architecture in which the observation matrix can be configured freely. A fixed array of $p_0\ge n$ transducers produces the raw signal $C_0x_t$, and a configurable matrix $U\in\R^{p\times p_0}$ forms $p$ measurement outputs according to
\begin{equation}
C(U)=U C_0.
\label{eq:combiner}
\end{equation}
We assume that the measurement noise enters after this transformation and that its covariance $R_o$ does not depend on $U$. This assumption is appropriate when noise from the detector or readout electronics is dominant. Models with significant noise in the raw sensor channels, for which the effective noise covariance depends on $U$, are beyond the scope of this paper. The matrix $U$ abstracts configurable measurement patterns implemented, for example, by digital micromirror devices \cite{duarte2008single} and reprogrammable coding metasurfaces \cite{li2019machine}. These devices have hardware-dependent configuration limits, whereas our idealized model allows arbitrary real-valued $U$ and does not impose sign, amplitude, or quantization constraints.
\begin{proposition}
\label{prop:combiner}
Suppose that $C_0$ has full column rank. A matching configuration exists for every positive definite $\Sigma$ if and only if $p\ge\rank(B)$. For any $L\in\R^{p\times r}$ with orthonormal columns, the matrix
\begin{equation}
U_L(\Sigma):=\sqrt{\lambda}\,R_o^{1/2}\,L\,F^\top\Sigma^{-1}C_0^\dagger
\label{eq:selector}
\end{equation}
matches $\Sigma$. Here $C_0^\dagger$ is the Moore--Penrose pseudoinverse, and $L$ assigns the $r$ actuation directions to the $p$ measurement channels. Every matching matrix has the form $U_L(\Sigma)+Y$ for some such $L$ and some $Y$ satisfying $YC_0=0$.
\end{proposition}
\begin{proof}
Necessity follows from Proposition~\ref{prop:rank}. Let $Z:=R_o^{-1/2}UC_0$ and $\Gamma:=\sqrt\lambda\,\Sigma^{-1}F$. Equation \eqref{eq:char} becomes $Z^\top Z=\Gamma\Gamma^\top$, so $Z$ and $\Gamma^\top$ have the same Gram matrix. Because $\Gamma$ has rank $r$, this holds exactly when $Z=L\Gamma^\top$ for a matrix $L$ with $L^\top L=I_r$. Such a matrix exists exactly when $p\ge r$. Finally, $C_0^\dagger C_0=I_n$, so every solution is $U=R_o^{1/2}L\Gamma^\top C_0^\dagger+Y$ with $YC_0=0$. Setting $Y=0$ gives \eqref{eq:selector}.
\end{proof}
The sensor in \eqref{eq:selector} measures the actuation directions weighted by the current precision $\Sigma^{-1}$. As the belief becomes more certain, it increases its gain to maintain a constant innovation covariance. This gain can become unbounded as $\Sigma$ approaches singularity, so hardware limits on $U$ restrict the covariance region in which exact matching is possible.
\subsection{Fixed measurement directions with configurable gains}
Suppose instead that the measurement directions are fixed and only their gains can be changed. Write $c_i^\top$ for the $i$th row of $\tilde C_0$ and assume independent channel noise with variance $\sigma_i^2$. The observation and noise matrices are
\begin{equation}
C(u)=\mathrm{diag}(u_1,\dots,u_p)\tilde C_0,\qquad
R_o=\mathrm{diag}(\sigma_1^2,\dots,\sigma_p^2).
\label{eq:gain-array}
\end{equation}
\begin{proposition}
\label{prop:gain}
For the architecture \eqref{eq:gain-array}, matching is possible at $\Sigma$ if and only if the conic feasibility problem
\begin{equation}
\textstyle\sum_{i=1}^{p}\theta_i\,c_ic_i^\top
=\lambda\,\Sigma^{-1}FF^\top\Sigma^{-1},\qquad \theta_i\ge0,\ \ i=1,\dots,p,
\label{eq:cone}
\end{equation}
has a solution. Any solution gives the matching gains $u_i=\sigma_i\sqrt{\theta_i}$.
\end{proposition}
This follows by substituting the diagonal matrices in \eqref{eq:gain-array} into the sensor information matrix in \eqref{eq:char}.
Thus, the required matrix must lie in the cone generated by the available directions $c_ic_i^\top$. Feasibility therefore depends on the measurement directions and cannot be guaranteed from the number of gain-controlled channels alone. By contrast, a fully configurable observation matrix requires only $\rank(B)$ measurement channels because their directions can also be changed.
%%%%%%%%%%%%%%%%%%%%%%%%%%%%%%%%%%%%%%%%%%%%%%%%%%%%%%%%%%%%%%%%%%%%%%%%%%%%%%%
\section{Consequences of Matching}
\label{sec:conseq}
\noindent Matching has two important consequences. First, the covariance dynamics are identical for all sensors satisfying the matching condition. Second, the resulting actuation problem is independent of the particular matching sensor. We establish these results next.
\subsection{The covariance under matching}
\begin{proposition}
\label{prop:cov}
Suppose that matching is maintained on $[0,T]$. Then the covariance satisfies the linear equation
\begin{equation}
\dot\Sigma_t=A_t\Sigma_t+\Sigma_tA_t^\top+Q-D^\star,
\label{eq:lyap}
\end{equation}
and is therefore the same for every matching sensing policy. Let $t_\star$ be the first time at which the solution of \eqref{eq:lyap} loses positive definiteness. If $D^\star\preceq Q$, then $t_\star=+\infty$. When $Q\succ0$, this condition is equivalent to
\begin{equation}
\lambda\le\lambda^\star:=\bigl[\lambda_{\max}\bigl(Q^{-1/2}BR_a^{-1}B^\top Q^{-1/2}\bigr)\bigr]^{-1}.
\label{eq:lamstar}
\end{equation}
If $A_t\equiv0$, then $\Sigma_t=\Sigma_0+t(Q-D^\star)$ and
\begin{equation}
t_\star=\Bigl[-\lambda_{\min}\bigl(\Sigma_0^{-1/2}(Q-D^\star)\Sigma_0^{-1/2}\bigr)\Bigr]^{-1}
\label{eq:tstar}
\end{equation}
when that eigenvalue is negative, and $t_\star=+\infty$ otherwise.
\end{proposition}
\begin{proof}
Substituting \eqref{eq:match} into the Riccati equation removes its sensor-dependent quadratic term and gives \eqref{eq:lyap}. If $\Phi_{t,s}$ is the state transition matrix of $A_t$, its solution is
\[
\Sigma_t=\Phi_{t,0}\Sigma_0\Phi_{t,0}^\top+
\int_0^t\Phi_{t,s}(Q-D^\star)\Phi_{t,s}^\top ds.
\]
If $Q-D^\star\succeq0$, this expression remains positive definite for every $t$. For $Q\succ0$, the same matrix inequality is equivalent to \eqref{eq:lamstar}. When $A_t=0$, positive definiteness of $\Sigma_0+t(Q-D^\star)$ gives \eqref{eq:tstar} directly.
\end{proof}
This result gives the PIC temperature a sensing interpretation. Through \eqref{eq:match}, $\lambda$ determines the rate at which measurements drive the conditional mean and reduce the belief covariance. When $Q\succ0$ and $\lambda\le\lambda^\star$, the covariance remains positive definite for all time. Thus, positive definiteness imposes no finite matching horizon, provided that a feasible matching sensor exists along the resulting trajectory. When $Q\succ0$, $A_t\equiv0$, and $\lambda>\lambda^\star$, the covariance reaches the boundary at $t_\star$. With nonzero drift, \eqref{eq:lamstar} remains sufficient but need not be necessary.
\subsection{Separation of sensing and actuation}
Proposition~\ref{prop:cov} shows that the covariance trajectory is independent of the particular matching sensor. The next result establishes the corresponding invariance of the conditional-mean law. Consequently, sensor selection within the matching class reduces to a pointwise optimization.
\begin{assumption}
\label{ass:schedule}
The solution of \eqref{eq:lyap} remains positive definite on $[0,T]$, and a measurable, locally bounded matching sensing policy exists along that trajectory.
\end{assumption}
\begin{theorem}[Separation within the matching class]
\label{thm:sensor}
Under Assumption~\ref{ass:schedule},
fix any Markov actuation policy for which the conditional-mean diffusion is unique in law.
Every matching sensing policy then gives the same law for $\mu_t$. Hence the optimal sensor within the matching class is obtained pointwise from
\begin{equation}
u^s_t\in\argmin\{\rho(u):\ u \text{ matches } \Sigma_t\}
\label{eq:pointwise}
\end{equation}
whenever the minimum is attained by an admissible policy. This sensing policy remains optimal when the actuation is optimized jointly with it.
\end{theorem}
\begin{proof}
Proposition~\ref{prop:cov} makes $\Sigma_t$ identical for every matching sensor. The instantaneous diffusion covariance of the conditional mean is also identical because it equals $D^\star$, even though its factor $\Sigma_tC(u^s_t)^\top R_o^{-1/2}$ can differ. By uniqueness in law, $\mu_t$ therefore has the same distribution under every matching sensor \cite[Ch.~5.4]{karatzas1991brownian}. The belief costs and actuation cost are consequently unchanged. Only $\E\int_0^T\rho(u^s_t)dt$ depends on the chosen sensor, and minimizing it reduces to \eqref{eq:pointwise}.
\end{proof}
For the fully configurable observation matrix, the pointwise minimization has an explicit solution. We use $\rho(U)=\|U\|_F^2$, where $\|\cdot\|_F$ denotes the Frobenius norm, to penalize the total squared sensing gain.
\begin{proposition}
\label{prop:power}
Suppose that $C_0$ has full column rank and $R_o=\mathrm{diag}(\sigma_1^2,\dots,\sigma_p^2)$. Define $G_t:=F^\top\Sigma_t^{-1}C_0^\dagger$, and let $\delta_1\ge\cdots\ge\delta_r$ be the eigenvalues of $G_tG_t^\top$. If $\sigma_{(1)}^2\le\cdots\le\sigma_{(p)}^2$ are the measurement-noise variances in increasing order, the minimum sensing cost is
\begin{equation}
\lambda\sum_{i=1}^{r}\delta_i\,\sigma_{(i)}^2,
\label{eq:sorting}
\end{equation}
and is attained by pairing the eigendirection associated with $\delta_i$ with the measurement channel having noise variance $\sigma_{(i)}^2$.
\end{proposition}
\begin{proof}
Every matching matrix has the form $U_L(\Sigma_t)+Y$ with $YC_0=0$. The two terms are orthogonal in the Frobenius inner product, so the minimum requires $Y=0$. Therefore,
\[
\|U_L(\Sigma_t)\|_F^2
=\lambda\tr\!\left(R_o\,L\,G_tG_t^\top L^\top\right),
\]
to be minimized over matrices $L$ with orthonormal columns. The trace rearrangement inequality gives the minimum by pairing the largest eigenvalue of $G_tG_t^\top$ with the smallest measurement-noise variance, the next largest eigenvalue with the next smallest variance, and so on. This gives \eqref{eq:sorting}.
\end{proof}
Thus, once the common covariance trajectory has been computed, sensor selection reduces to an independent static optimization at each time. Dynamic programming is required only for the actuation problem.
%%%%%%%%%%%%%%%%%%%%%%%%%%%%%%%%%%%%%%%%%%%%%%%%%%%%%%%%%%%%%%%%%%%%%%%%%%%%%%%
\section{Path Integral Control Under Matching}
\label{sec:pic}
\noindent The sensing policy has been reduced to the pointwise choice \eqref{eq:pointwise}. We now optimize the actuation and show that the standard path-integral construction applies exactly. Fix a deterministic matching policy selected by \eqref{eq:pointwise} and write $\rho_t:=\rho(u^s_t)$. The functions $\Sigma_t$ and $\rho_t$ are now known, so the value function $V(t,\mu)$ satisfies
\begin{multline}
-\partial_t V = q(\mu,\Sigma_t)+\rho_t+\nabla V^\top\! A_t\mu+\tfrac12\tr(D^\star\nabla^2V) \\
+\min_{u^a}\bigl\{\tfrac12(u^a)^\top\! R_au^a+(u^a)^\top\! B^\top\!\nabla V\bigr\},
\label{eq:hjb}
\end{multline}
with $V(T,\mu)=\phi(\mu,\Sigma_T)$.
\begin{assumption}
\label{ass:reg}
The state costs $\bar q$ and $\bar\phi$ are bounded below, and the linear equation \eqref{eq:linear-pde} below admits a positive, bounded classical solution.
\end{assumption}
\begin{theorem}[Cole--Hopf linearization under matching]
\label{thm:main}
Under Assumptions~\ref{ass:schedule} and \ref{ass:reg}, the substitution $V=-\lambda\log\Psi$ converts \eqref{eq:hjb} into the linear PDE
\begin{equation}
-\partial_t\Psi=-\frac{q(\mu,\Sigma_t)+\rho_t}{\lambda}\Psi+\nabla\Psi^\top\! A_t\mu+\tfrac12\tr(D^\star\nabla^2\Psi),
\label{eq:linear-pde}
\end{equation}
with terminal condition $\Psi(T,\mu)=\exp(-\phi(\mu,\Sigma_T)/\lambda)$. Let $\bar\mu_s$ denote the passive matched belief process
\begin{equation}
 d\bar\mu_s=A_s\bar\mu_s\,ds+(D^\star)^{1/2}d\bar\beta_s,
\label{eq:passive}
\end{equation}
where $\bar\beta_s$ is an $n$-dimensional standard Brownian motion, and define its accumulated cost by
\begin{equation}
S_{t,T}:=\phi(\bar\mu_T,\Sigma_T)+\int_t^T\bigl(q(\bar\mu_s,\Sigma_s)+\rho_s\bigr)ds.
\label{eq:path-cost}
\end{equation}
Then the Feynman--Kac formula gives
\begin{equation}
\Psi(t,\mu)=\E\!\left[e^{-S_{t,T}/\lambda}\mid \bar\mu_t=\mu\right].
\label{eq:fk}
\end{equation}
The optimal actuation is
\begin{equation}
u^{a\star}=\lambda R_a^{-1}B^\top\nabla\log\Psi.
\label{eq:optimal-control}
\end{equation}
\end{theorem}
\begin{proof}
Minimizing \eqref{eq:hjb} over $u^a$ gives $u^{a\star}=-R_a^{-1}B^\top\nabla V$ and contributes $-\tfrac12\nabla V^\top BR_a^{-1}B^\top\nabla V$. Substituting $V=-\lambda\log\Psi$, so that $\nabla V=-\tfrac{\lambda}{\Psi}\nabla\Psi$ and $\nabla^2V=-\tfrac{\lambda}{\Psi}\nabla^2\Psi+\tfrac{\lambda}{\Psi^2}\nabla\Psi\nabla\Psi^\top$, the two terms quadratic in $\nabla\Psi$ combine into
\begin{equation}
\tfrac{\lambda}{2\Psi^2}\,\nabla\Psi^\top\bigl(D^\star-\lambda BR_a^{-1}B^\top\bigr)\nabla\Psi,
\label{eq:cancel}
\end{equation}
which vanishes precisely because of the matching condition \eqref{eq:match}. This cancellation is the only point in the linearization where matching is required. Multiplying the remaining terms by $-\Psi/\lambda$ gives \eqref{eq:linear-pde}, and $V=-\lambda\log\Psi$ gives \eqref{eq:optimal-control}. For \eqref{eq:fk}, It\^o's formula applied to $e^{-\frac1\lambda\int_t^s(q(\bar\mu_\tau,\Sigma_\tau)+\rho_\tau)d\tau}\Psi(s,\bar\mu_s)$ along \eqref{eq:passive} shows that its drift vanishes by \eqref{eq:linear-pde}. The bounds in Assumption~\ref{ass:reg} make this local martingale a true martingale, and equating its expectations at $s=t$ and $s=T$ gives \eqref{eq:fk} \cite{karatzas1991brownian}.
\end{proof}
The sensing cost $\rho_s$ is deterministic once a matching policy is fixed. It therefore multiplies \eqref{eq:fk} by a factor independent of $\mu$ and has no effect on $\nabla\log\Psi$. This is the precise sense in which the two designs separate. The sensor is chosen from \eqref{eq:pointwise}, and the actuation is computed from \eqref{eq:fk}.
For a receding-horizon implementation, one first integrates the linear covariance equation \eqref{eq:lyap} and computes the corresponding matching sensor from \eqref{eq:selector}. The actuation update is then the standard information-theoretic MPPI update \cite{williams2018information}. At time step $\Delta t$, actuation perturbations with covariance $\lambda R_a^{-1}/\Delta t$ generate belief-mean increments with covariance $D^\star\Delta t$, exactly reproducing the passive process \eqref{eq:passive}.
\begin{remark}[Scope]
\label{rem:scope}
The result is optimal within the matching class specified in Problem~\ref{prob:main}. Without that restriction, the covariance is a controlled state and the sensing and actuation decisions remain coupled through a nonlinear HJB equation. We do not claim that a matching sensor is globally optimal among all possible sensors, and we do not bound the corresponding performance gap.
\end{remark}
Although the dynamics are linear, the resulting control problem can remain nontrivial when additional requirements such as chance constraints are imposed \cite{maity2025optimal}. In such settings, the path-integral formulation remains useful because it provides a sampling-based approach to policy synthesis.
%%%%%%%%%%%%%%%%%%%%%%%%%%%%%%%%%%%%%%%%%%%%%%%%%%%%%%%%%%%%%%%%%%%%%%%%%%%%%%%
\section{Numerical Study}
\label{sec:num}
\noindent We use three numerical tests to answer practical questions left by the analysis. The first checks whether matching gives the exact control law. The second compares sensing designs in a multi-agent task. The third measures the cost of computing the matching sensor as the state dimension grows.
\subsection{Exactness under matching and error without it}
\label{sec:num-pde}
\begin{figure}[t]
\centering
\includegraphics[width=\columnwidth]{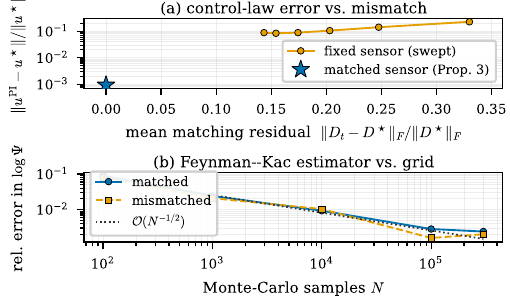}
\caption{(a) Control error relative to the HJB solution as matching is violated. The star marks the matching sensor. (b) Monte Carlo error relative to the grid solution of \eqref{eq:linear-pde}.}
\label{fig:theory}
\end{figure}

Theorem~\ref{thm:main} states that the path-integral law is exactly optimal under matching. We test this claim on a two-dimensional problem that is small enough to solve by finite differences. We use $A=0$, $B=I$, $Q=0.5I$, $R_a=I$, $\Sigma_0=0.16I$, a quadratic goal cost and a smooth obstacle-avoidance cost. The horizon is $1$\,s, and the selected temperature ($\lambda=1.2\lambda^\star$) gives a feasible horizon of $1.6$\,s.
We solve both the linear equation \eqref{eq:linear-pde} and the original nonlinear HJB equation on a $131\times131$ grid with 2500 time steps. Under the matching sensor \eqref{eq:selector}, the relative $\ell_2$ errors over the grid interior $[-1.6,1.6]^2$ are $2.3\times10^{-4}$ in value and $9.4\times10^{-4}$ in control. These errors are consistent with the finite-difference discretization and decrease under grid refinement.
We then replace the matched sensor by fixed diagonal sensors with the same initial total innovation rate. Writing $D_t:=D(\Sigma_t,u^s_t)$, we measure the departure from \eqref{eq:match} by the mean matching residual $\|D_t-D^\star\|_F/\|D^\star\|_F$. As this residual grows from $0.14$ to $0.33$, the control error grows from $8.9\times10^{-2}$ to $2.3\times10^{-1}$, compared with $9.4\times10^{-4}$ under matching. Figure~\ref{fig:theory}(a) shows this trend. Figure~\ref{fig:theory}(b) separately verifies that Monte Carlo sampling converges to the solution of the linear equation at the expected $\mathcal O(N^{-1/2})$ rate. Without matching, the sampler still converges, but the resulting linear equation no longer represents the original HJB equation.
\subsection{Six-dimensional multi-agent closed loop}
\label{sec:num-multi}
\begin{figure}[t]
\centering
\includegraphics[width=\columnwidth]{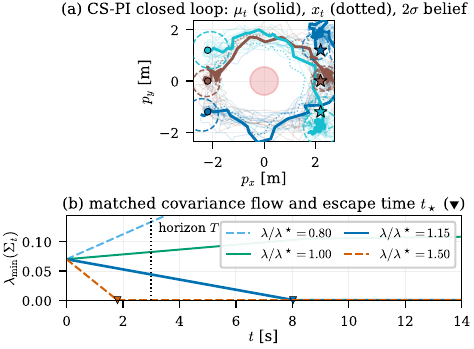}
\caption{(a) Matched PIC trajectories (labeled CS-PI, for controlled-sensing PIC). Solid curves are conditional means, dotted curves are true states, dashed curves are $2\sigma$ belief ellipses, and the shaded disc is the hazard. (b) Smallest covariance eigenvalue at four temperatures. The triangles mark the escape time $t_\star$ of \eqref{eq:tstar}, i.e., the predicted feasible horizon, and the dotted vertical line marks the task horizon $T$.}
\label{fig:traj}
\end{figure}

Three planar agents exchange positions while avoiding a hazard and one another. Their six position coordinates are fully actuated, and the fully configurable observation matrix maps ten raw sensor channels to six measurement outputs, the minimum number allowed by Proposition~\ref{prop:rank}. Process noise, control weights, initial uncertainty, and channel noise are anisotropic.
The experiment lasts $3$\,s. The selected temperature is $15\%$ above the infinite-horizon threshold, but Proposition~\ref{prop:cov} gives a feasible horizon of $8.02$\,s. The sensing cost is $0.02\|U\|_F^2$. The proposed matched PIC controller uses 512 samples, a time step of $0.05$\,s, and a receding planning horizon of $0.7$\,s.
Figure~\ref{fig:traj}(a) shows representative closed-loop trajectories. The conditional mean is not smooth because measurement innovations continuously move it. Figure~\ref{fig:traj}(b) shows how the smallest covariance eigenvalue changes with temperature and confirms the feasible-horizon prediction.
We compare the matched PIC controller with three baselines. The \emph{fixed-pattern} sensor keeps the direction of $U$ constant and adjusts only its scalar gain to satisfy $\tr(D_t)=\tr(D^\star)$. The \emph{log-determinant} sensor chooses $U$ at each step to maximize $\log\det(I+D_t)$ subject to the same constraint. The \emph{certainty-equivalent} controller uses the fixed pattern but evaluates the belief costs \eqref{eq:cost-aug} at $\Sigma\equiv0$. All methods use the same cost functional, temperature, horizon, and sample count, and all operate at the same total innovation rate. Since $A=0$, they therefore share the same trajectory for the total uncertainty $\tr(\Sigma_t)$, and the comparison isolates how the sensing cost and the allocation of innovation affect performance.
\begin{table}[t]
\centering
\small
\caption{Closed-loop results over 200 trials with equal total innovation rate. Total-cost entries show mean $\pm$ standard error.}
\label{tab:main}
\setlength{\tabcolsep}{2.4pt}\footnotesize
\begin{tabular}{lcccccc}
\toprule
Method & Total $J$ & Task & $\|U\|_F^2$ & Haz. & Confl. & Resid. \\
\midrule
Matched PIC       & $\mathbf{141.9\!\pm\!1.8}$ & $132.6$ & $\mathbf{155.0}$ & $3.0\%$ & $16.5\%$ & $\mathbf{0.000}$ \\
Fixed pattern     & $151.6\!\pm\!1.8$ & $\mathbf{129.2}$ & $373.5$ & $\mathbf{1.0\%}$ & $19.0\%$ & $0.471$ \\
Log-det sensor    & $144.4\!\pm\!1.7$ & $129.5$ & $248.3$ & $\mathbf{1.0\%}$ & $\mathbf{15.0\%}$ & $0.130$ \\
Certainty equiv.  & $160.2\!\pm\!2.2$ & $137.8$ & $373.5$ & $2.0\%$ & $23.0\%$ & $0.471$ \\
\bottomrule
\end{tabular}
\\[1pt]
{\footnotesize Task excludes sensing cost. $\|U\|_F^2$ is the time-averaged squared sensing gain. Haz. and Confl. are the fractions of trials with hazard entry and inter-agent conflict (separation below $0.35$\,m). Resid. is the mean relative matching residual.}
\end{table}
Table~\ref{tab:main} shows that matched PIC attains the lowest total cost. Its differences from the fixed-pattern and certainty-equivalent designs exceed three combined standard errors, while its difference from the log-determinant design is about one combined standard error. Its average squared sensing gain is $59\%$ lower than that of the fixed-pattern sensor and $38\%$ lower than that of the log-determinant design. The task costs of the three sensing policies differ by at most $1.3$ combined standard errors, so the total-cost reduction comes mainly from the sensing cost rather than improved task performance.
This comparison also clarifies what matching does not guarantee. The fixed-pattern and log-determinant sensors have slightly lower hazard-entry rates, and the log-determinant sensor has the lowest conflict rate. Matching is designed to make the path-integral law exact and to minimize the sensing cost within the matching class. It is not designed to minimize estimation error or to dominate every unrestricted sensing policy.
\subsection{Scalability and feasibility}
Finally, we evaluate \eqref{eq:selector} for fully actuated systems with 4, 8, and 20 states. The median computation times are 77, 110, and $251\,\mu$s, respectively, on one 2.8\,GHz CPU core. In every case, the relative matching residual is below $3\times10^{-15}$. The online computation consists of the closed-form sensing matrix and the linear covariance equation \eqref{eq:lyap}, rather than a nonlinear Riccati solve.
%%%%%%%%%%%%%%%%%%%%%%%%%%%%%%%%%%%%%%%%%%%%%%%%%%%%%%%%%%%%%%%%%%%%%%%%%%%%%%%
\section{Conclusion}
\noindent We showed that a programmable sensor can enforce the matching condition required by path integral control in Gaussian belief space. Matching is possible only when the sensor has at least as many independent measurement channels as the plant has actuation directions. For a fully configurable observation matrix, this condition is sufficient and gives a closed-form minimum-cost matching sensor. Once matching holds, the covariance follows a common linear equation, sensing is optimized pointwise, and the actuation HJB equation is exactly linearizable through the Cole--Hopf transformation. Future work will compare the matching-constrained design with unrestricted sensing and control co-design and will extend the analysis to nonlinear observations and intermittent matching.
\setlength{\IEEEilabelindent}{0pt}
\bibliographystyle{IEEEtran}
\bibliography{references_cs}
\end{document}